\documentclass[sigconf,nonacm,pbalance=true]{acmart}
\usepackage{amsmath}
\usepackage{graphicx}
\usepackage{booktabs}
\usepackage{tabularx}
\usepackage{url}
\AtBeginDocument{}

\newcommand{\term}[1]{\mbox{\texttt{#1}}}
\newcommand{\co}{CO$_2$e}
\usepackage{tikz}
\usetikzlibrary{arrows.meta,positioning,calc}
\definecolor{figblue}{HTML}{000000}
\definecolor{figbluelight}{HTML}{FFFFFF}
\definecolor{figamber}{HTML}{000000}
\definecolor{figamberlight}{HTML}{F5F5F5}
\definecolor{figgray}{HTML}{333333}
\definecolor{figgraylight}{HTML}{F6F6F6}

\title{An Ontology Extension for Reproducible Workflow Energy and Carbon Accounting}
\author{Yagmur Kati}
\affiliation[obeypunctuation=true]{%
  \institution{Humboldt-Universit\"at zu Berlin},\\
  10099 \city{Berlin}, \country{Germany}}
\email{yagmur.kati@hu-berlin.de}

\author{Ulf Leser}
\affiliation[obeypunctuation=true]{%
  \institution{Humboldt-Universit\"at zu Berlin},\\
  10099 \city{Berlin}, \country{Germany}}
\email{leser@informatik.hu-berlin.de}

\newcommand{\new}[1]{#1}

\begin{document}
\begin{abstract}
Workflow evidence is often scattered across repositories, traces, and monitoring systems, making computations harder to reproduce and resource use harder to compare. We extend the ontology of VIVO, an open-source research information system, with classes that separate reusable workflows and steps from their runs and step executions, and connect them with researchers and publications in a public, searchable graph. Run and step records store their resource values together with how they were obtained: method, data source, coverage, carbon-intensity source and time window. The records are also linked to code and engine versions, inputs, execution environments, and, where archived, traces. Kubernetes and Slurm collectors import cluster records into the same model. Users can follow a publication to its computational evidence and compare selected runs using means and sample standard deviations for energy, carbon, CPU time, and duration. The records follow the FAIR principles, and openly sharing them supports controlled comparisons of code or configuration changes aimed at reducing energy use and emissions. We evaluate the extension with five competency questions, answered by SPARQL queries over 100 runs on a Kubernetes and a Slurm cluster. All runs use measured node energy and grid carbon intensities matched to their run time. Step values reconcile with run values wherever both share the same accounting scope and coverage. The extension is deployed in the VIVO portal of the collaborative research center SFB~1404 FONDA. Other institutions can adopt the model through local collectors.
\end{abstract}

\maketitle

\section{Introduction}\label{sec:intro}
\new{Publishing the energy use and carbon emissions of scientific workflows lets researchers see the environmental cost of their computations and check whether a change reduces it. The data for this are spread over workflow traces, scheduler records, monitoring systems and code repositories. A reader of an article usually cannot find the computation behind it. A sound comparison of two runs also needs the code version, inputs, hardware and accounting method, and for carbon, the electricity region and time \cite{ivie}. Throughout this paper, carbon means carbon dioxide equivalent (\co): the climate effect of all greenhouse gases, expressed as the amount of CO$_2$ with the same effect. This paper extends the ontology of the research information system VIVO so that workflow runs and their steps store their energy and carbon values with how they were obtained, linked to code, inputs, researchers and publications.}

\new{Several ontologies describe computations. PROV-O (the W3C provenance ontology) represents entities, activities and agents \cite{prov}. The Open Provenance Model for Workflows (OPMW) builds on PROV-O. It separates workflow templates from their executions and links workflows to code, authors and publications \cite{opmw}. A framework based on OPMW publishes and browses workflow definitions and runs \cite{opmwsharing}. Workflow Run RO-Crate packages the provenance of a run with its inputs, outputs and code \cite{wrroc}. The Semantic Sensor Network ontology and its core, SOSA, describe sensors and their observations \cite{sosa}.}

\new{Monitoring tools measure or estimate energy use, and carbon accounting combines energy with grid intensity.} Kepler exports \new{energy metrics for Kubernetes containers} \cite{kepler}. Nf-PEAK attributes CPU-package and DRAM energy to processes and Nextflow tasks \cite{nfpeak}. \new{Green Algorithms estimates the carbon footprint of a computation from its resource use and location \cite{green}. A value from one of these tools can only be compared with another if the measurement boundary, attribution method, coverage and carbon-intensity source are known.}

\new{However, none of these models alone connects these parts. Provenance ontologies record what ran, but have no properties for energy or carbon values, or for their measurement method and coverage. SOSA can describe observations of any entity, but defines no classes for workflows, steps or runs. Energy tools produce numbers, but do not keep them with the code, inputs and publication they belong to. Prometheus, which stores Kepler metrics, keeps data for only 15 days by default. VIVO has no classes for workflow executions or their energy use. As a result, a reader cannot go from an article to the energy and carbon values of its runs and see how they were measured.}

\new{We therefore build on VIVO, an open-source research information system used by universities and research centers \cite{vivo}. It stores researchers, organizations, publications, grants and projects as RDF and offers public profile pages, search, web forms for editing, access control and SPARQL access. Its ontology can be extended, as shown for plasma science \cite{plasma}. We extend VIVO instead of using PROV-O, OPMW or RO-Crate alone for two reasons. First, VIVO is where readers already look for an institution's research, so run records appear next to the people and publications they belong to. Second, VIVO already provides the public portal, search and access control that a separate provenance store would need. The extension defines its own classes and properties. From PROV-O it reuses only the types \term{prov:Entity}, for workflows, and \term{prov:Activity}, for runs and step executions, and the time properties \term{prov:startedAtTime} and \term{prov:endedAtTime}. The records follow the FAIR principles \cite{fair}: they are findable (stable URIs, search), accessible (HTTP, SPARQL), interoperable (RDF, the ontology, PROV-O, QUDT) and reusable (methods, sources, provenance).}

\new{As a use case, consider a group that changes its workflow, for example to a new tool version or more CPUs per task, and wants to know whether its energy use fell. They run the workflow several times before and after the change on the same cluster. VIVO lists all runs under the workflow. The comparison view filters runs by cluster and node use and shows the mean and standard deviation of energy, carbon, CPU time and duration for the selected runs, first before and then after the change. The step records show which steps account for the differences. A reader of the resulting article follows a link to these runs and sees the method, versions and traces behind each value. With traces or RO-Crates alone, the group would have to collect and align the energy data by hand. The extension is deployed in the VIVO portal of the collaborative research center SFB~1404 FONDA\footnote{Foundations of Workflows for Large-Scale Scientific Data Analysis.}, where it links the center's workflows and their runs to researcher profiles and publications.}

\new{This paper makes four contributions. (1) An ontology extension that links workflows and steps to runs and step executions, and stores their resource values with the method and context of each value (Section~\ref{sec:onto}). (2) Collectors for Kubernetes and Slurm and a publisher that write these records to VIVO (Section~\ref{sec:collect}). The collectors and publisher form a middleware layer between the clusters and VIVO. The ontology does not depend on one workflow engine. (3) VIVO pages that compare repeated runs of a workflow and plot the values of each run (Section~\ref{sec:compare}). (4) An evaluation of the ontology with competency questions on the records of 100 runs on two clusters (Section~\ref{sec:eval}), and public code, ontology and data (Section~\ref{sec:avail}).}

\section{Ontology Design}\label{sec:onto}
\new{The extension adds the namespace \term{rm:} (run metadata) to VIVO's ontology~\cite{ontology}. Its core has 22 classes and 148 properties. An optional second file adds 5 classes for research software around workflows, such as schedulers and workflow tools. The core has two layers. Definitions describe a workflow and its steps, which stay the same across runs. Execution records describe one run and its steps, with measured values and context. Table~\ref{tab:onto} lists the classes and main properties.}

\subsection{Definitions and Executions}
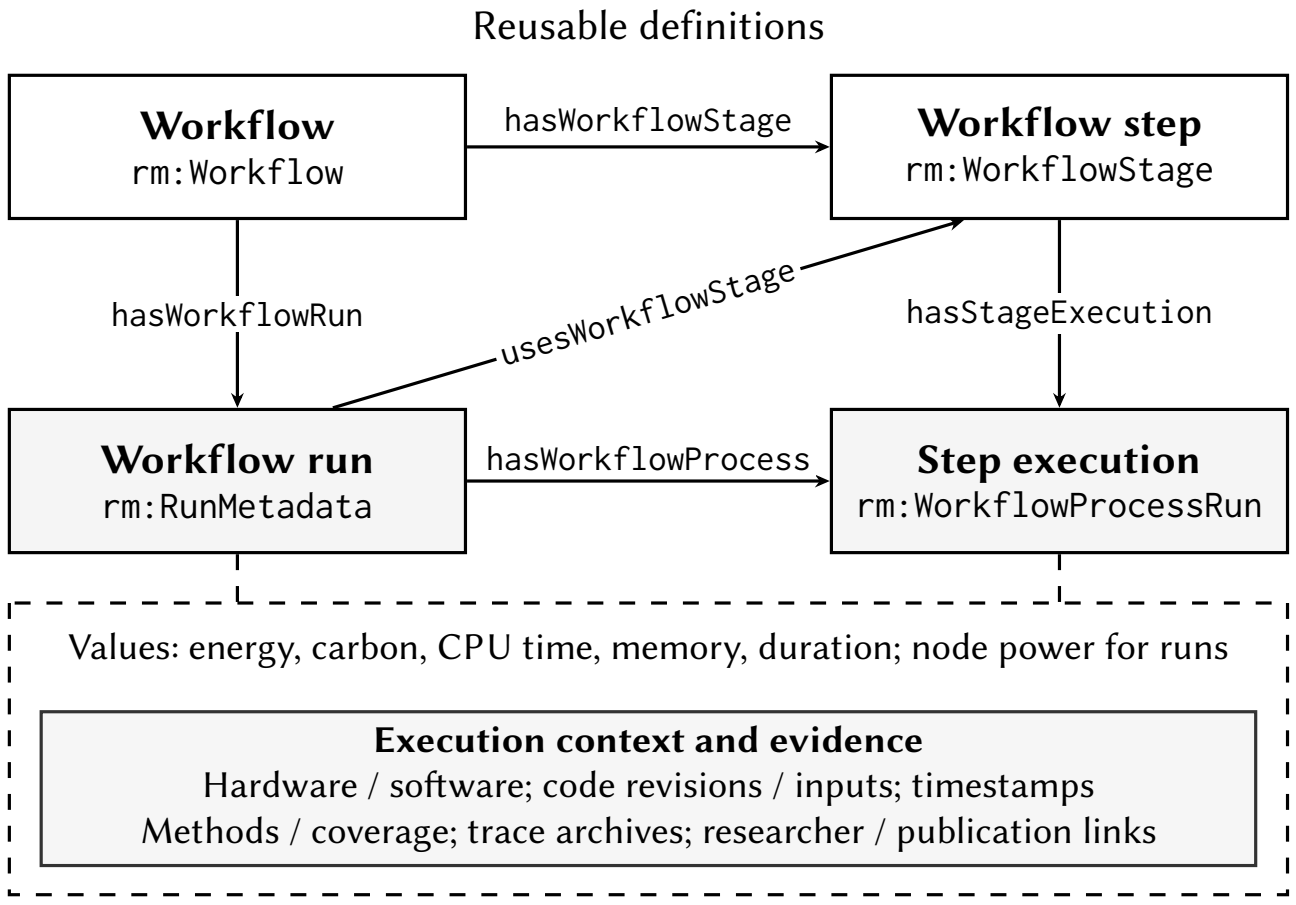
\begin{figure}[t]
\centering
\resizebox{\columnwidth}{!}{%
\begin{tikzpicture}[x=1pt,y=1pt,
  >={Stealth[length=2.8pt,width=2.4pt]},
  line width=0.6pt,
  rec/.style={draw,minimum width=86pt,minimum height=27pt,inner sep=1pt,
    align=center,font=\fontsize{8}{9.4}\selectfont},
  defn/.style={rec,fill=white},
  exec/.style={rec,fill=black!4},
  prop/.style={font=\ttfamily\fontsize{6.8}{7.6}\selectfont,
    fill=white,inner sep=1pt},
  ctx/.style={font=\sffamily\fontsize{7.2}{8.6}\selectfont,align=center}]
  \node[font=\sffamily\fontsize{8}{9.4}\selectfont] at (120.5,23)
    {Reusable definitions};
  \node[defn] (wf) at (43,0)
    {\textsf{\textbf{Workflow}}\\[-1pt]
     {\ttfamily\fontsize{7.3}{8.4}\selectfont rm:Workflow}};
  \node[defn] (st) at (198,0)
    {\textsf{\textbf{Workflow step}}\\[-1pt]
     {\ttfamily\fontsize{7.3}{8.4}\selectfont rm:WorkflowStage}};
  \node[exec] (run) at (43,-63)
    {\textsf{\textbf{Workflow run}}\\[-1pt]
     {\ttfamily\fontsize{7.3}{8.4}\selectfont rm:RunMetadata}};
  \node[exec] (pr) at (198,-63)
    {\textsf{\textbf{Step execution}}\\[-1pt]
     {\ttfamily\fontsize{7.3}{8.4}\selectfont rm:WorkflowProcessRun}};

  \draw[->] (wf.east) -- (st.west)
    node[prop,midway,above=0.6pt] {hasWorkflowStage};
  \draw[->] (run.east) -- (pr.west)
    node[prop,midway,above=0.6pt] {hasWorkflowProcess};
  \draw[->] (wf.south) -- (run.north)
    node[prop,midway] {hasWorkflowRun};
  \draw[->] (st.south) -- (pr.north)
    node[prop,midway] {hasStageExecution};
  \draw[->] ([xshift=18pt]run.north) -- ([xshift=-18pt]st.south)
    node[prop,midway,sloped] {usesWorkflowStage};

  \draw[dash pattern=on 3pt off 3pt] (0,-86) rectangle (241,-141);
  \draw[dash pattern=on 3pt off 3pt] (run.south) -- (43,-86);
  \draw[dash pattern=on 3pt off 3pt] (pr.south) -- (198,-86);
  \node[ctx] at (120.5,-95)
    {Values: energy, carbon, CPU time, memory, duration; node power for runs};
  \node[ctx,draw=black!80,fill=black!3.5,minimum width=229pt,
    minimum height=29pt,inner sep=1.5pt] at (120.5,-121)
    {\textbf{Execution context and evidence}\\
     Hardware / software; code revisions / inputs; timestamps\\
     Methods / coverage; trace archives; researcher / publication links};
\end{tikzpicture}%
}
\caption{Definitions and execution records, with forward OWL properties shown and inverses omitted. The dashed box summarizes the values and execution context attached to run and step-execution records.}
\Description{Four boxes in two rows. Reusable definitions: Workflow points to Workflow step via hasWorkflowStage. Per-run records: Workflow run points to Step execution via hasWorkflowProcess. Workflow points down to Workflow run via hasWorkflowRun; Workflow step points down to Step execution via hasStageExecution; Workflow run points diagonally to Workflow step via usesWorkflowStage. A dashed box below the execution records lists run and step values and their execution context and evidence.}
\label{fig:model}
\end{figure}

\new{Figure~\ref{fig:model} shows the four core classes. A \term{Workflow} describes one workflow, for example nf-core/rangeland~\cite{rangeland}: its code, purpose, research field, authors, responsible researcher, publications and input data. A \term{WorkflowStage} is one named step in it, such as a Nextflow process or a Snakemake rule. A \term{RunMetadata} record is one execution of the workflow, with one code version, one input set and one cluster. A \term{WorkflowProcessRun} is the work of one step in one run. One step often starts many tasks, such as one per input file. The collector sums them into one record and keeps their count and traces. A step execution is therefore an accounting unit, not one operating-system process.}

\begin{table}[t]
\new{%
\caption{\new{Classes and main data properties of the extension (prefix \term{rm:}). Figure~\ref{fig:model} shows the object properties between the core classes.}}
\label{tab:onto}
\footnotesize
\begin{tabularx}{\columnwidth}{@{}>{\raggedright\arraybackslash}p{0.36\columnwidth}>{\raggedright\arraybackslash}X@{}}
\toprule
\textbf{Class} & \textbf{Meaning} \\
\midrule
\texttt{Workflow} & a workflow: code, purpose, people, publications \\
\texttt{WorkflowStage} & a step of a workflow, defined once \\
\texttt{RunMetadata} & one execution of a workflow \\
\texttt{WorkflowProcessRun} & that step executed in one run, with its values \\
\texttt{InputDataset} & an input dataset of a run \\
\texttt{ComputeCluster} & the cluster a run used \\
\texttt{WorkflowEngine} & the engine that executed a run \\
\texttt{EnergySourceType} and five \texttt{\dots MethodType} classes & fixed lists of types for the energy source and for the methods of energy, CPU time, memory, duration and carbon \\
\texttt{Trace} & archived traces (two subclasses below) \\
\quad\texttt{RunTrace} & the traces of one run \\
\quad\texttt{TraceCollection} & the traces of a group of runs \\
\midrule
\textbf{Data properties} & \textbf{On run and step records (\dag: run records only)} \\
\midrule
Energy & \texttt{energyKWh}, \texttt{energyCalculationMethod}, \texttt{energyMethodType}, \texttt{energySourceType}, \texttt{energyMetricSource}, \texttt{energyMeasurementCoverage}\textsuperscript{\dag}, \texttt{energyMeasurement\allowbreak CoveragePercent}\textsuperscript{\dag}, \texttt{energyCalculationUses\allowbreak FallbackEstimate}, \texttt{slurmAccounting\allowbreak EnergyKWh}\textsuperscript{\dag} \\
Carbon & \texttt{carbonEmissionKgCO2e}, \texttt{carbonIntensity\allowbreak AssumptionKgCO2ePerKWh}, \texttt{carbonIntensitySource}, \texttt{carbonIntensityZone}, \texttt{carbonIntensityWindowStart}/\texttt{End}, \texttt{carbonIntensityEmissionsBasis}, \texttt{carbonCalculationMethod}, \texttt{carbonMethodType} \\
Resources & \texttt{cpuTimeSeconds}, \texttt{durationSeconds}, \texttt{memoryPeakGB}, \texttt{taskCount}, \texttt{nodeUse}\textsuperscript{\dag} \\
Node\textsuperscript{\dag} & \texttt{nodePowerAvgW}, \texttt{nodePowerMaxW}, \texttt{nodeIdlePowerW}, \texttt{energyAboveIdleKWh}, \texttt{nodePowerReadings}, \texttt{gridCarbonIntensityHours}, \texttt{cpuTemperatureAvgC}, \texttt{fanSpeedAvgRPM} \\
Methods & \texttt{cpuTimeCalculationMethod}, \texttt{cpuTimeMethodType}, \texttt{memoryCalculationMethod}, \texttt{memoryMethodType}, \texttt{durationCalculationMethod}, \texttt{durationMethodType}, \texttt{idlePowerMethod}\textsuperscript{\dag}, \texttt{temperatureCalculationMethod}\textsuperscript{\dag} \\
Context & \texttt{executionHost}\textsuperscript{\dag}, \texttt{computeCluster}\textsuperscript{\dag}, \texttt{traceArchive}\textsuperscript{\dag}, \texttt{prov:startedAtTime}, \texttt{prov:endedAtTime} \\
\bottomrule
\end{tabularx}}
\end{table}

\new{Object properties with domains, ranges and inverses connect the classes (Figure~\ref{fig:model}). Further classes describe the context of a run: its input dataset, cluster and workflow engine. \term{Trace} has two subclasses: \term{RunTrace} for the archived traces of one run, and \term{TraceCollection} for trace sets that a group publishes for many runs. \term{hasTrace} links a run or workflow to its traces. Workflows and runs are also typed as \term{vivo:InformationResource}, so VIVO lists them with other research outputs. The ontology uses no cardinality restrictions. Instead, the publisher checks the required fields of each record before upload (Section~\ref{sec:arch}).}

\new{A step is identified by its workflow and its process name. If a new workflow version renames, splits or merges steps, users must check which steps still do the same work before comparing them.}

\new{In VIVO, users reach these records from researcher, publication, workflow and run pages. VIVO stores the searchable metadata. Detailed traces stay in linked archives, which must also be public for others to repeat the work.}

\subsection{Measurements and Context}
\new{Each run and step record stores energy, carbon, CPU time, memory and duration. Run records also store the average, maximum and idle power of the node, and the energy above idle: the run energy minus idle power times duration. Further properties say how each value was obtained: source, method, scope, coverage, and a flag for fallback estimates. The energy source and the methods of energy, CPU time, memory, duration and carbon also have a type from a fixed list. Coverage, the share of the node's energy assigned to a run, is also stored as a number in percent. For example, \term{rm:energyMethodType} is whole-node measurement, CPU-package measurement, CPU-time share, Kepler pod attribution, or scaled Kepler pod attribution. Carbon values also record the intensity factor, region, emissions basis, source and time window. CPU time, duration, memory, idle power, node power, temperatures and fan speeds also have method properties. Each property with a unit also names it as a QUDT unit (\nolinkurl{qudt.org}) with \term{rm:unit}.}

\new{\textbf{One value per quantity.} A record holds one value of each quantity: one energy value (\term{rm:energyKWh}), one average power, one energy above idle, and so on. The method, source, coverage and fallback properties of the same record describe the energy value. The collector picks it by fixed rules (Section~\ref{sec:attr}): the measured energy of the whole node when a run had its node to itself, otherwise the share of node energy attributed to the run, with the attribution rule in its method field. A second measurement of the same energy has its own property. On Slurm, \term{rm:slurmAccountingEnergyKWh} holds the energy that Slurm accounting reports, from node power read every 30\,s. It is stored only when its average power lies within the lowest and highest power reading of the node during the job. Mean and standard deviation use \term{rm:energyKWh}, never the Slurm value. Before comparing selected runs, users should check that their energy sources, accounting methods and measurement boundaries are compatible (CQ2, Section~\ref{sec:eval}). Storing any number of measurements, each as its own observation with its method, as in SOSA \cite{sosa}, is future work.}

Associated metadata identifies code revisions and repository links, workflow-engine versions, container images, input identities, execution hosts, hardware capacities, operating-system information, and trace archives. Step records obtain shared execution details through their parent run. \new{If monitoring archives are available, they also record server temperatures and fan speeds. Heat can lower the CPU frequency, and fans add to the node's energy use, so these records help find differences in the conditions of runs.}

\new{For the plots of the run page, two run properties store a list of readings as one text value: the node power during the run (\texttt{rm:node\allowbreak Power\allowbreak Readings}) and the grid carbon intensity in the hours around it (\texttt{rm:grid\allowbreak Carbon\allowbreak Intensity\allowbreak Hours}).}

\section{Collection and Accounting}\label{sec:collect}
\subsection{Publication Architecture}\label{sec:arch}
After a run, one command reads its traces, scheduler records and monitoring data, writes the record as RDF/Turtle and publishes it, without manual copying. A metrics audit retains the values and calculation methods used to construct each record. \new{Before upload, the publisher checks that each record has the required structure and fields. It then sends the record to VIVO as an authorized SPARQL update.} Stable identifiers connect executions to workflows, datasets, researchers, and infrastructure. A publication receipt records the submitted file's SHA-256 checksum, run URI, and response status. \new{With the audit and the receipt, reported values can be checked against the collected data and the submitted file can be identified. Only authorized accounts can write to VIVO.} The implementation is available in the project repository \cite{publisher}.

Both deployments use bare metal clusters. \new{In the Kubernetes deployment, Kepler reads the power meter of each node (ACPI) and the CPU energy counters (Intel RAPL), and attributes energy to pods. Prometheus scrapes and stores these metrics.} Collectors combine them with workflow traces and pod metadata. The implementation includes Nextflow, Snakemake, Airflow, and Spark profiles.

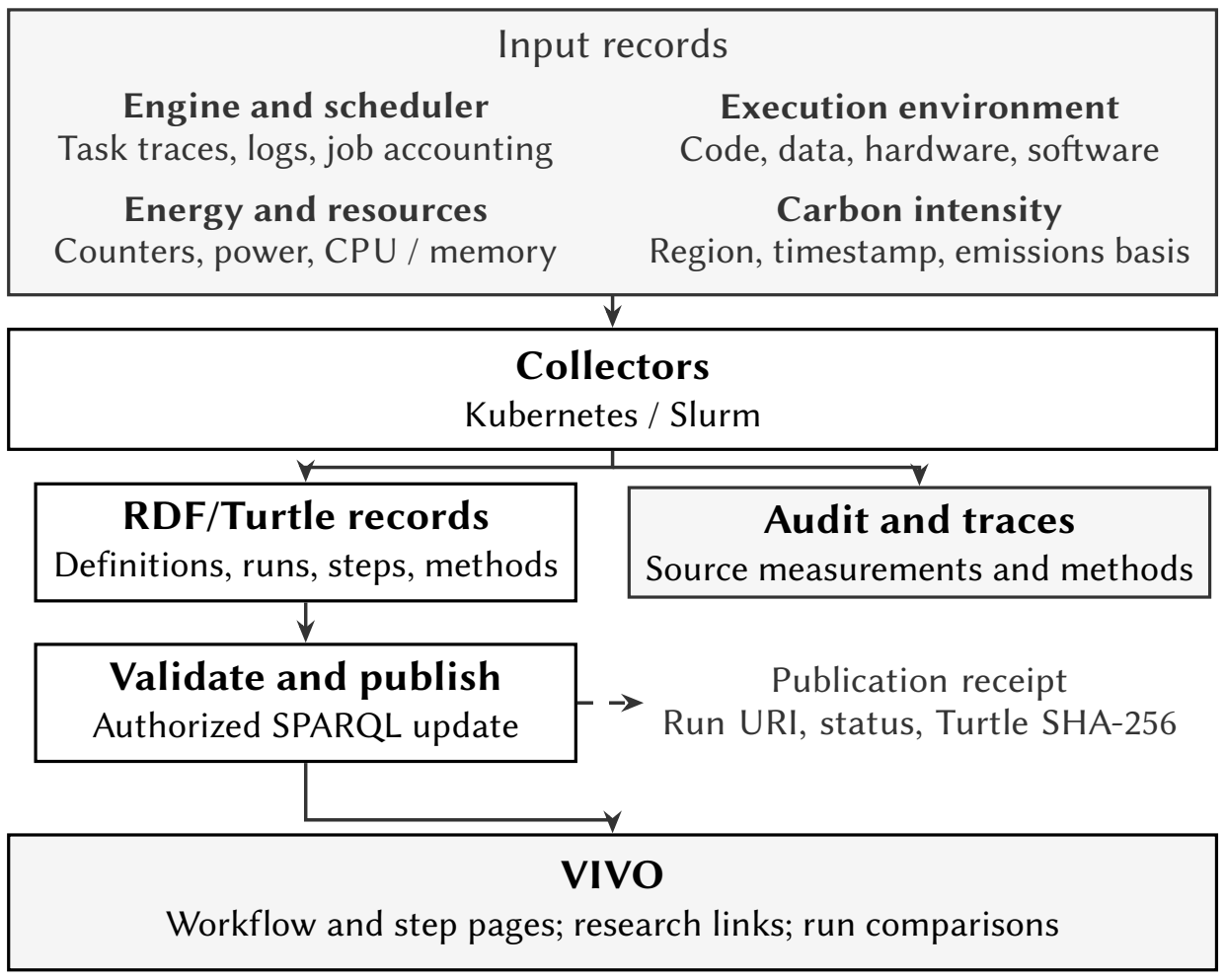
\begin{figure}[t]
\centering
\resizebox{\columnwidth}{!}{%

\begin{tikzpicture}[x=1cm,y=1cm,
  >={Stealth[length=1.5mm,width=1.2mm]},
  flow/.style={draw=figgray,line width=.65pt,->},
  block/.style={draw=figblue,line width=.6pt,
    fill=figbluelight,align=center,font=\sffamily\fontsize{8}{9}\selectfont,
    inner sep=3pt,minimum height=.73cm},
  small/.style={font=\sffamily\fontsize{7.1}{8}\selectfont,text=figgray,align=center}]
  \path[use as bounding box] (0,0) rectangle (8.35,6.50);
  \draw[draw=figgray,line width=.6pt,fill=figgraylight]
    (.15,4.55) rectangle (8.20,6.45);
  \node[font=\sffamily\fontsize{8}{9}\selectfont,text=figgray] at (4.175,6.20)
    {Input records};
  \node[small] at (2.13,5.65)
    {\textbf{Engine and scheduler}\\Task traces, logs, job accounting};
  \node[small] at (6.22,5.65)
    {\textbf{Execution environment}\\Code, data, hardware, software};
  \node[small] at (2.13,4.96)
    {\textbf{Energy and resources}\\Counters, power, CPU / memory};
  \node[small] at (6.22,4.96)
    {\textbf{Carbon intensity}\\Region, timestamp, emissions basis};
  \node[block,minimum width=8.05cm,minimum height=.80cm] (adapter) at (4.175,3.92)
    {\textbf{Collectors}\\
     \fontsize{7.1}{8}\selectfont Kubernetes / Slurm};
  \draw[flow] (4.175,4.55) -- (adapter.north);
  \node[block,minimum width=3.60cm] (rdf) at (2.13,2.90)
    {\textbf{RDF/Turtle records}\\\fontsize{7.1}{8}\selectfont Definitions, runs, steps, methods};
  \node[block,minimum width=3.60cm,draw=figgray,fill=figgraylight] (audit) at (6.22,2.90)
    {\textbf{Audit and traces}\\\fontsize{7.1}{8}\selectfont Source measurements and methods};
  \draw[flow] (adapter.south) -- (4.175,3.40) -- (2.13,3.40) -- (rdf.north);
  \draw[flow] (4.175,3.40) -- (6.22,3.40) -- (audit.north);
  \node[block,minimum width=3.60cm] (publisher) at (2.13,1.83)
    {\textbf{Validate and publish}\\\fontsize{7.1}{8}\selectfont Authorized SPARQL update};
  \draw[flow] (rdf.south) -- (publisher.north);
  \node[small,text width=3.45cm] (receipt) at (6.22,1.83)
    {Publication receipt\\Run URI, status, Turtle SHA-256};
  \draw[flow,dashed] (publisher.east) -- (receipt.west);
  \node[block,minimum width=8.05cm,draw=figamber,fill=figamberlight,
    minimum height=.90cm] (vivo) at (4.175,.50)
    {\textbf{VIVO}\\
     \fontsize{7.1}{8}\selectfont Workflow and step pages; research links; run comparisons};
  \draw[flow] (publisher.south) -- (2.13,1.05) -- (4.175,1.05) -- (vivo.north);
\end{tikzpicture}
}
\caption{Collectors produce common RDF and retain linked accounting evidence. Validation and publication connect execution records to VIVO views.}
\Description{Monochrome diagram of evidence sources, collectors, RDF, retained audits, publication, and VIVO views.}
\label{fig:architecture}
\end{figure}

On Slurm, the Intelligent Platform Management Interface (IPMI) provides node-level power readings. Slurm accounting supplies job intervals, node allocations, and IPMI energy totals\new{. These totals are the node energy for jobs on a shared node and a second value for exclusive jobs}. Additional collectors can map other clusters' traces, scheduler records, and sensor data to the same model (Figure~\ref{fig:architecture}).

\subsection{Energy and Resource Attribution}\label{sec:attr}
\new{If no other workload used the node, the Kubernetes collector reads the node counter \texttt{kepler\_\allowbreak node\_\allowbreak platform\_\allowbreak joules\_\allowbreak total} from Prometheus and takes its increase over the run. Kepler fills this counter from the node's ACPI power meter. This is the measured energy of the node, including idle power. Older records summed the per-pod counter \texttt{kepler\_\allowbreak container\_\allowbreak joules\_\allowbreak total} instead. Short pods could have too few scrape points, so their energy was estimated from the counter range and flagged. The node meter cannot split energy by step. Kubernetes step records hold CPU time, duration, task counts and memory, and energy only where Kepler measured the step's pods. The available step energy values do not add up to the whole-node energy. CPU time is summed over the run's tasks, and the record names its source. Accumulated CPU time differs from wall-clock duration, and overlapping step durations cannot be summed into run duration.}

For Slurm jobs allocated an entire node, sampled IPMI power is integrated over time and scaled to the job duration. The resulting whole-node energy, including idle power, is assigned to the job\new{. Facility} cooling and networking are excluded. The method records sampling intervals, temporal coverage, and duration scaling. On shared nodes, job energy is estimated from its share of busy CPU time. \new{Step energy is the run energy split by step CPU-time share. The run's CPU time covers the whole job, including the Nextflow process and container starts, while step CPU time covers only the tasks.} \new{Workloads dominated by GPU, memory or I/O need a different allocation rule, and the method field records whichever rule is used.}

\subsection{Carbon-Intensity Source and Timing}
We collected grid carbon-intensity data from Electricity Maps \cite{electricitymaps} to estimate workflow \co\ emissions from recorded energy. For energy $E_h$ in Wh and intensity $I_h$ in g~\co/kWh over interval $h$, emissions in g~\co\ are
\begin{equation}
 C_r=10^{-3}\sum_h E_h I_h.
\label{eq:carbon}
\end{equation}
\new{Grid intensity changes during the day with the share of wind and solar power. Both collectors therefore split the run energy, using the sampled node power, into the 15-minute intervals it covers and apply the factor of each interval, or hourly factors where the source has no finer values.}

\new{Each record states its emissions basis, lifecycle \co\ or direct CO$_2$, since the two must not be mixed. Cooling,} networking, and embodied emissions are included only where the stated accounting boundary covers them.

\section{Comparing Repeated Executions}\label{sec:compare}
\begin{figure*}[t]
  \centering
    \includegraphics[width=\textwidth]{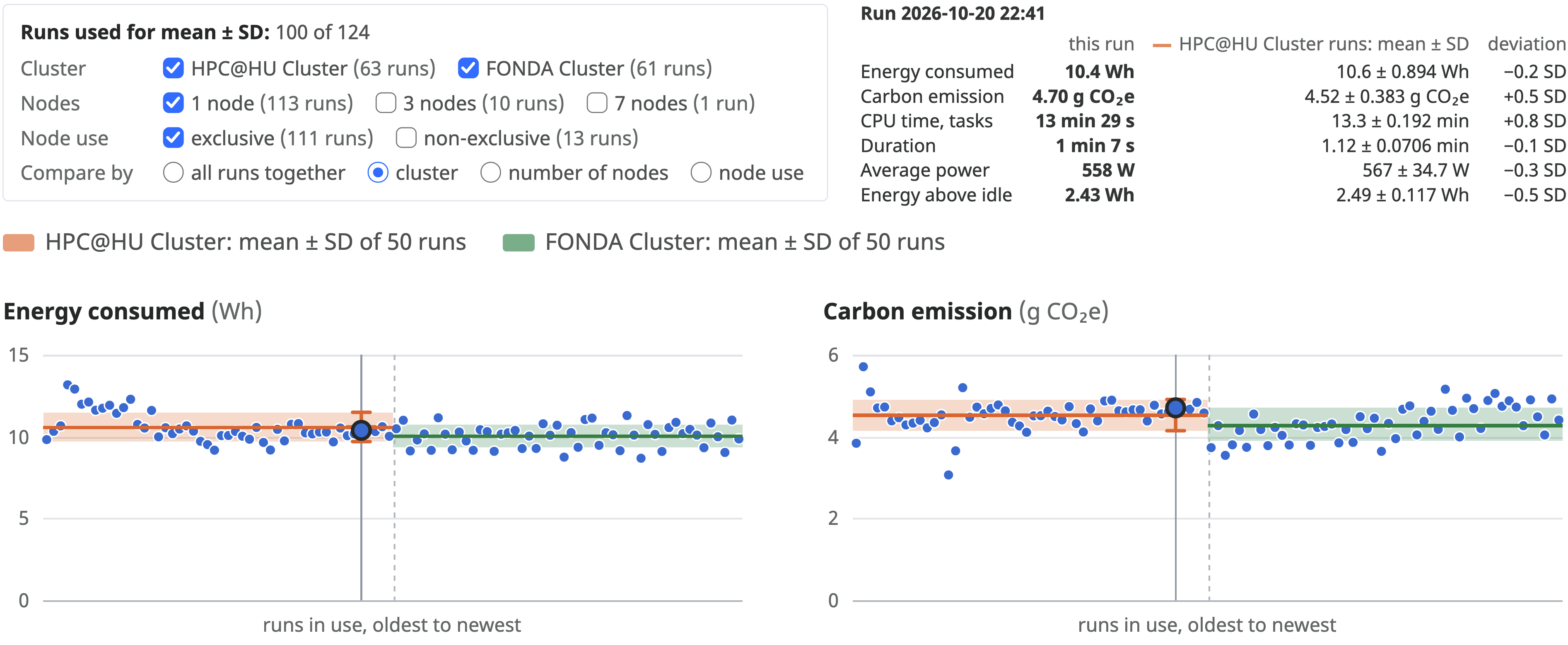}
  \caption{\new{VIVO comparison view of the workflow. The filters keep the 100 runs that had one node to themselves. ``Compare by: cluster'' computes the mean $\pm$ one sample standard deviation (SD) for each cluster. The dashed line separates the 50 runs on HPC@HU (left, orange band) from the 50 runs on the FONDA cluster (right, green band). Each blue circle is one run, ordered by start time within its cluster. The large circle marks the run under the mouse pointer, with its hover box at the top right.}}
  \Description{Screenshot of the VIVO comparison view. Top left: filter box with cluster, number of nodes, node use, and a Compare by choice set to cluster; 100 of 124 runs are used. Top right: hover box of one HPC@HU run with its energy, carbon, task CPU time, duration, average power and energy above idle, the mean and standard deviation of the 50 HPC@HU runs, and its deviation in standard deviations. Bottom: scatter plots of energy in Wh and carbon in g CO2e per run. The HPC@HU runs come first with an orange band, the FONDA runs second with a green band, separated by a dashed line.}
  \label{fig:comparison}
\end{figure*}

\new{Workflow pages plot energy, carbon, the CPU time of the tasks, duration, average node power and energy above idle for each run. A further plot shows the stage mix of each run: the share of each step in the CPU time of the run. Step pages show the same view for one step: its energy, carbon, CPU time and duration in each run, with the same filters and mean $\pm$ SD.} The interface filters runs by cluster, node count, shared or exclusive use, and operator, and allows individual exclusions. \new{Under ``Compare by,'' it computes mean and SD over all selected runs together, or separately per cluster, number of nodes, node use or operator, each group with its own band. Figure~\ref{fig:comparison} compares the two clusters of Section~\ref{sec:eval}, the FONDA Kubernetes cluster and the HPC@HU Slurm cluster. The demonstration paper discusses this comparison~\cite{demo}.} Selecting a run displays its measurements, the mean $\pm$ sample standard deviation of the selected runs, its deviation from the mean in SD units, and energy-measurement coverage. \new{Clicking a blue circle (Figure~\ref{fig:comparison}) opens the page of the run, with its hardware, software, methods and any published traces, and links to the pages of its step executions, which give the same values and methods for each step.} \new{The view of Figure~\ref{fig:comparison} is available at \href{https://vivo-fonda.hu-berlin.de/rangeland}{\nolinkurl{vivo-fonda.hu-berlin.de/rangeland}}}.

For each metric, the view reports the mean and sample standard deviation (denominator $n-1$) of the available values. Missing values are omitted\new{, and} fewer than two values yield no standard deviation. The $\bar{x}\pm s_x$ band describes observed dispersion, rather than a confidence interval or proof of improvement.

\new{Each run page adds five plots of its own record: CPU time per step, the run energy split into idle energy and energy above idle, node power over the run against idle power, the grid carbon intensity around the run, and the position of the run among runs of the same workflow with the same cluster, node use and node count, with their mean $\pm$ SD.}

Comparisons of a single code, engine, or configuration change require baseline and modified runs with matched inputs and other controllable conditions, equivalent scientific results, and compatible accounting methods and boundaries. The records document these conditions\new{, and repeated runs of both versions with an uncertainty analysis are needed before an improvement can be attributed to the change.}

Similar energy totals can accompany different durations\new{, as our demonstration paper shows for the two clusters~\cite{demo}.}

\section{Evaluation}\label{sec:eval}
\new{We evaluate the ontology with competency questions, the questions an ontology must be able to answer~\cite{cq,cqjournal}. We derived five from the use case in Section~\ref{sec:intro} (CQ1--CQ5, Table~\ref{tab:cq}). SPARQL queries export the run records, step sums and carbon sources, and a script selects the evaluation runs and checks the values. The questions apply to any run in VIVO. We answer them for the \emph{nf-core/\allowbreak rangeland} test profile, version~1.0.0~\cite{rangeland,rangelandchapter}. Of the 218 runs of 20 workflows in VIVO, 124 are of this profile, including the 100 runs of our demonstration paper~\cite{demo}.}

\begin{table}[t]
\new{%
\caption{Competency questions and the properties that answer them.}
\label{tab:cq}
\footnotesize
\begin{tabularx}{\columnwidth}{@{}>{\raggedright\arraybackslash}p{0.42\columnwidth}>{\raggedright\arraybackslash}X@{}}
\toprule
\textbf{Question} & \textbf{Properties} \\
\midrule
CQ1. Which runs of a workflow ran on the same cluster with a node to themselves? & \texttt{workflow}, \texttt{computeCluster}, \texttt{nodeUse}, \texttt{executionHost} \\
CQ2. Which energy source does each run use, and does it use a fallback estimate? & \texttt{energyMetricSource}, \texttt{energy\allowbreak Calculation\allowbreak UsesFallback\allowbreak Estimate} \\
CQ3. Do the step records add up to the run? & \texttt{hasWorkflowProcess}, \texttt{energyKWh}, \texttt{cpuTimeSeconds}, \texttt{taskCount} \\
CQ4. Which carbon source and basis does each run use? & \texttt{carbonIntensitySource}, \texttt{carbonIntensity\allowbreak EmissionsBasis}, \texttt{carbonIntensity\allowbreak TemporalGranularity} \\
CQ5. Which code, engine, images and inputs did a run use, and who and which publications link to it? & \texttt{gitCommit}, \texttt{workflowEngine\allowbreak Version}, \texttt{containerImage}, \texttt{inputData}, \texttt{runOperator}, \texttt{responsible\allowbreak Researcher}, \texttt{usedIn\allowbreak Publication} \\
\bottomrule
\end{tabularx}}
\end{table}

\new{\textbf{CQ1 and CQ2.} 100 of these runs had one node to themselves: 50 on the FONDA cluster and 50 on HPC@HU. All 100 have energy, carbon, CPU time, duration, task count, energy source, carbon-intensity basis and the fallback flag. All use measured node energy, and none uses a fallback estimate. Each run has 12 step records, 1200 in total.}

\new{\textbf{CQ3.} On HPC@HU, step energy and carbon add up to the run values to floating-point precision, and the task counts match (280 per run). Step CPU time adds up to 54--57\% of the run CPU time, because the two differ in scope and method: the run value is Slurm's CPU time of the whole job, the step values are the tasks' CPU time from the Nextflow trace. On the FONDA cluster, step CPU time and task counts match the run values exactly. Step energy covers only the pods that Kepler measured, so it does not add up to the whole-node energy (Section~\ref{sec:attr}). The method fields of the records state each of these differences.}

\new{\textbf{CQ4.} All runs use 15-minute Electricity Maps factors for Germany with lifecycle emissions.}

\textbf{CQ5.} All runs name their code commit, workflow engine version, container images, input data and who ran them, and link through their workflow to its responsible researchers and the chapter that describes it~\cite{rangelandchapter}.

\new{\textbf{Ontology checks.} The reasoner HermiT~\cite{hermit} finds the ontology consistent, with no unsatisfiable class, also when loaded with PROV-O and all records exported from VIVO. The pitfall scanner OOPS!~\cite{oops} reports no critical pitfall.}

\section{\texorpdfstring{\new{Availability and Repeatability}}{Availability and Repeatability}}\label{sec:avail}
\new{The ontology is public as two OWL/Turtle files, the core and an optional research software module \cite{ontology}. It is plain OWL, so it can be used in any RDF store, not only in VIVO. The collectors, publisher and VIVO page templates are public in a second repository \cite{publisher}. It also holds the SPARQL queries of Section~\ref{sec:eval}, their results, a script that recomputes the numbers, and the steps of the reasoner check. All run records can be browsed at \href{https://hu.berlin/vivo}{\nolinkurl{hu.berlin/vivo}}, with links to trace archives where these are published. The workflow and its test inputs are public \cite{rangeland}, and the records name what is needed to rerun it (CQ5), although energy values will differ on other hardware.}

\section{Discussion and Conclusion}
The extension makes workflow accounting discoverable alongside the research that used it and supports evaluating changes intended to reduce energy use and carbon emissions under documented execution conditions.

\new{\textbf{Scale and maintenance.} Each run adds one record plus one record per step. The comparison pages query only the runs of one workflow. For larger installations, VIVO can use an external triple store. Collectors must follow changes in the trace formats of workflow engines.}

\new{\textbf{Links to other graphs.} All records have stable URIs. VIVO stores ORCID iDs and DOIs for researchers and publications, which link run records to graphs such as ORCID, Crossref or Wikidata.}

\new{\textbf{Applicability and limits.} The ontology does not depend on how energy is measured. A cluster can publish records with any source that gives the energy of a run, such as IPMI on Kubernetes nodes, or RAPL or an external power meter on Slurm. A new collector maps the source to the same properties and states the method. To connect a cluster, a site needs such an energy source, the traces of the workflow engine, and a VIVO account that may send SPARQL updates. The extension should also work on managed Kubernetes in a public cloud, but we did not test it. There, hardware counters are usually not visible inside the virtual machines, so power can only be estimated with a model (e.g., Kepler) or taken from the provider's coarse reports. The method then marks the values as estimates, and they must not be compared with measured ones. A run on several nodes has one value for all nodes, not one per node. The other method details, such as how idle power or temperatures were obtained, are free text, so software cannot compare them without parsing them. Power readings and grid carbon intensities are stored as one compact series per run, next to numeric summaries (average and maximum power, and the energy-weighted grid intensity), so SPARQL queries the summaries, not single readings. The ontology still uses a placeholder namespace, which the permanent namespace \nolinkurl{w3id.org/workflow-energy/run-metadata} will replace in the next release.}

\new{To repeat an analysis, users need the original inputs, usable software versions, traces and environment records. Links alone are not enough.} The move to this namespace, controlled vocabularies for the other methods, observation records, and validated PROV/RO-Crate export would remove these limits and improve reuse. Further evaluation should test measurement accuracy \new{against a reference meter,} collector overhead\new{, and the effect of a code change on energy}. \new{Future extensions could record GPUs in the same way as CPUs: their utilization, memory use, power and energy, each with its method and coverage.}

\begin{acks}
This work was funded by the Deutsche Forschungsgemeinschaft (DFG, German Research Foundation) - Project No. 414984028 (SFB 1404 FONDA).

We thank Vasilis \new{Bountris}, Detlev Conrad Mielczarek, and Robert Sombrutzki for useful discussions and for their support in accessing and using the computing clusters.
\end{acks}

\bibliographystyle{ACM-Reference-Format}
\bibliography{refs}
\end{document}